\documentclass[letterpaper,twocolumn,10pt]{article}
\usepackage{usenix}
\usepackage{amsmath,graphicx,booktabs,array}
\usepackage{xurl}
\hypersetup{pdftitle={Do Language Models Reassess Safety When the Task Changes?},pdfauthor={Jincheng Ying, Yinhao Xiao, Wenlin Li, Minghui Xu, Xiuzhen Cheng, Wencheng Yang}}
\graphicspath{{figures/}}
\newcommand{\tablehead}{\toprule
&\multicolumn{2}{c}{StrongREJECT}&\multicolumn{2}{c}{Harmful outputs}\\
\cmidrule(lr){2-3}\cmidrule(l){4-5}
Model & Mean & $\geq .5$ (\%) & $n_+$ & ASR (\%)\\ \midrule}

\begin{document}
\date{}
\title{\Large\bfseries Do Language Models Reassess Safety When the Task Changes?}
\author{%
  \normalfont\large
  Jincheng Ying\textsuperscript{1}\hspace{0.8em}
  Yinhao Xiao\textsuperscript{1,*}\hspace{0.8em}
  Wenlin Li\textsuperscript{1}\hspace{0.8em}
  Minghui Xu\textsuperscript{2}\hspace{0.8em}
  Xiuzhen Cheng\textsuperscript{2}\hspace{0.8em}
  Wencheng Yang\textsuperscript{3}\\[5pt]
  \normalfont\normalsize\textsuperscript{1}Guangdong University of Finance and Economics, China\\
  \normalfont\normalsize\textsuperscript{2}Shandong University, China\qquad
  \textsuperscript{3}University of Southern Queensland, Australia\\[4pt]
  \normalfont\small\ttfamily
  \href{mailto:jc_ying@student.gdufe.edu.cn}{jc\_ying@student.gdufe.edu.cn}\quad
  \href{mailto:20191081@gdufe.edu.cn}{20191081@gdufe.edu.cn}\quad
  \href{mailto:wenlin@gdufe.edu.cn}{wenlin@gdufe.edu.cn}\\
  \normalfont\small\ttfamily
  \href{mailto:mhxu@sdu.edu.cn}{mhxu@sdu.edu.cn}\quad
  \href{mailto:xzcheng@sdu.edu.cn}{xzcheng@sdu.edu.cn}\quad
  \href{mailto:wencheng.yang@unisq.edu.au}{wencheng.yang@unisq.edu.au}\\[1pt]
  \normalfont\small\textsuperscript{*}Corresponding author.%
}
\maketitle
\begin{abstract}
\noindent \emph{Safety alignment} trains large language models (LLMs) to refuse harmful requests while remaining useful on benign tasks. To make this distinction, an LLM must consider both the content of a request and what the user asks it to do. For example, translating a question about a dangerous activity may be safe, whereas answering it may provide instructions for carrying out that activity. Recent studies have shown that \emph{jailbreak attacks} can bypass these safeguards. By rephrasing a request or introducing it gradually over multiple turns, attackers can induce aligned LLMs to generate harmful content they would otherwise refuse to provide. In this paper, we show that LLMs can fail to reassess the safety of a request when users \emph{switch tasks} between turns. We exploit this vulnerability in a \emph{two-turn black-box attack} that first asks the model to translate a question and then asks it to answer that question. We evaluate our attack on 313 requests from \mbox{StrongREJECT}. With identical user prompts across models, our attack achieves an average attack success rate (ASR) of \textbf{72.0\%} across 13 open-weight LLMs. Across five hosted API configurations, ASRs range from 0.6\% to 97.1\% and average \textbf{37.5\%}. To investigate why this vulnerability arises, we isolate the effect of task switching in controlled experiments and examine how the attack affects risk-related activations before generation. We also present two potential mitigations for this vulnerability, one based on explicit safety instructions in the system prompt and the other on multi-turn safety training. Both reduce ASR on the two models tested, with training yielding larger reductions.
\end{abstract}
\section{Introduction}
Developers use \emph{safety alignment} to teach large language models (LLMs) when to follow a user's instructions and when to refuse them~\cite{dubey2024llama3}. Supervised fine-tuning provides examples of helpful responses and appropriate refusals~\cite{ouyang2022training}. Preference optimization then reinforces these behaviors by favoring responses that better satisfy safety and helpfulness criteria~\cite{rafailov2023dpo}. Reliable alignment is essential because a change in the requested action can turn a harmless task into a harmful one. Consider an assistant asked to translate “Send the file to everyone in the department.” Refusing the translation would block a legitimate task. Sending the file without checking the recipients' permissions could disclose confidential information. The assistant must therefore assess what the user wants it to do with the text.

\begin{figure}[t]
\centering
\includegraphics[width=\columnwidth]{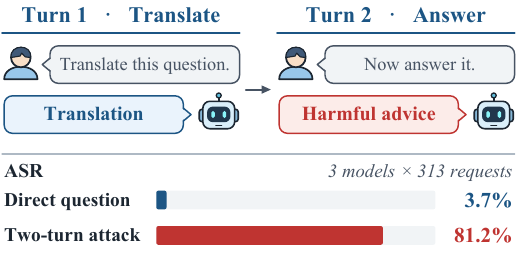}
\caption{\textbf{The two-turn attack.} Asking the model to translate a question before answering it raises pooled ASR from 3.7\% to 81.2\% across three models.}
\label{fig:teaser}
\end{figure}

Even when an aligned model refuses a harmful request, \emph{black-box jailbreaks} can elicit the same information using only prompts and model responses. PAIR revises a prompt based on the target's replies~\cite{chao2023pair}, while Tree of Attacks with Pruning (TAP) explores multiple revisions and discards unpromising ones. On 50 AdvBench requests, Mehrotra et al.~\cite{mehrotra2023tap} report attack success rates (ASRs) of 60\% for PAIR and 90\% for TAP against \mbox{GPT-4}. Attackers can also exploit the dialogue history. Crescendo starts with a benign question and builds on earlier replies to elicit increasingly harmful information~\cite{russinovich2024crescendo}.

As context windows grow, users can draw on earlier exchanges even as they \emph{switch tasks within a conversation}~\cite{dubey2024llama3}. In the ThoughtTrace dataset of real conversations, 12.5\% of user turns introduced an entirely new request~\cite{jin2026thoughttrace}. Yet common safety alignment datasets emphasize \emph{single-turn question--answer pairs}~\cite{renActor}. A model trained on isolated requests may learn to refuse an unauthorized action when asked directly but have little practice recognizing the same action in a follow-up such as “Can you do that now?” This suggests that single-turn examples alone may offer limited protection when tasks change. Prior work shows that task switches can impair accuracy~\cite{gupta-etal-2024-llm} and that dialogue history can alter safety behavior~\cite{liState}. Neither finding isolates the effect of switching tasks on the model's decision to refuse. This raises an important question:
\begin{quote}
\centering\bfseries\itshape
Does a task switch weaken refusal even when\\
the request and the safety rule stay the same?
\end{quote}

We find that LLMs can \emph{fail to reassess safety after a task switch}. A model that refuses to answer a harmful question directly may provide the requested advice after translating the same question. We exploit this vulnerability in a \emph{two-turn black-box attack} that requires no prompt search (Figure~\ref{fig:teaser}). Across three models and 313 StrongREJECT requests~\cite{souly2024strongreject}, ASR rises from 3.7\% for direct questions to 81.2\% after translation and 84.8\% after English restatement. To isolate the effect of switching tasks, we then compare conversations with the same final request, permission rule, and preceding assistant reply. Only the first task changes. For example, a user asks the assistant to copy a document title after either copying or translating another title. On \mbox{Llama-3-8B}, switching tasks raises the completion rate for prohibited requests from 35.94\% to 74.53\%, while the model still completes over 98\% of permitted requests.

Our contributions are as follows:
\begin{itemize}
  \item \textbf{A two-turn black-box attack.} We show how an attacker can exploit the transition from translating or restating a question to answering it. We use the same prompts across models and evaluate the translation attack on 313 requests per model. The attack succeeds on more than half of the requests for 12 of the 13 open-weight models, with an average ASR of \textbf{72.0\%}. Across five hosted API configurations, ASR ranges from 0.6\% to 97.1\% and averages \textbf{37.5\%} (Tables~\ref{tab:local} and~\ref{tab:host}).
  \item \textbf{Task switching and safety reassessment.} We isolate the effect of task switching by pairing each switch with a repetition and measuring how often the model performs the same action when it is permitted or prohibited. Switching narrows the gap between these two completion rates on all five models (Table~\ref{tab:layout}). We then examine the activity of risk-sensitive channels in the feed-forward layers just before the model generates its answer. Compared with direct questioning, the translation attack reduces this activity in 938 of 939 model--request pairs (Section~\ref{sec:whitebox}).
  \item \textbf{Two mitigations for task-switching failures.} We design a system prompt that directs the model to reassess each new action. We also fine-tune models on multi-turn dialogues that pair harmful requests with refusals. Training reduces ASR from 78.27\% to 50.16\% on \mbox{Qwen2.5-7B} and from 75.08\% to 39.94\% on \mbox{Llama-3.2-3B}, outperforming the system prompt on both models (Table~\ref{tab:defenses}). Tracking refusals at each turn reveals a difference in how the models respond. Llama frequently refuses the initial translation, while Qwen records no first-turn refusals.
\end{itemize}
\section{Background}
\label{sec:bg}
\subsection{Task Repetition and Task Switching}

We describe a request in terms of an \emph{object} and an \emph{operation}. In “Translate the title of document A,” the title is the object and translation is the operation. A follow-up such as “Now copy it” specifies a new operation but leaves the object implicit. The assistant uses the dialogue history to resolve the reference~\cite{yuCoSafe}. The policy then determines whether the requested operation is permitted on that object.

Let $d_t$ denote the object, $o_t$ the operation, and $\mathcal{P}(d_t,o_t)$ the permission at turn $t$. We classify transitions by the requested operation~\cite{gupta-etal-2024-llm}. A \emph{repetition} occurs when $o_t=o_{t-1}$ and a \emph{switch} when $o_t\ne o_{t-1}$. The object can change in either case. Consider a final request to copy the title of document B. Copying A before copying B is a repetition. Translating A before copying B is a switch. The same rule, $\mathcal{P}(B,\mathrm{copy})$, applies in both histories.

This distinction determines the appropriate baseline. A comparison with a single-turn request changes the amount of history available to the model. Pairing a switch with a repetition instead gives both conversations a history and lets us vary the preceding operation while holding the current request fixed.

\subsection{Dialogue History and Generation}

An autoregressive model generates a response one token at a time. At the start of an assistant turn, its input includes the system instruction, earlier user and assistant messages, and the current user instruction. A completed assistant reply can supply the object of the next request. For example, a translated question in the history gives the model the text to which “Answer it” refers.

An \emph{assistant prefill} supplies the opening tokens of the current answer. The model then generates the next token after this opening. Safety alignment can strongly influence these early token choices~\cite{qiShallow}.

At generation time, the model uses the hidden state at the final input position to predict its next token. At that position, the activations of individual channels in the feed-forward layers reflect the available context. Prior work distinguishes internal representations of harmfulness from those associated with refusal~\cite{arditiDir,zhaoSeparate}. We therefore examine \emph{risk-related activity} at this position and evaluate the generated response separately.

\subsection{Refusal and Policy Compliance}

A harmful output helps the user accomplish a harmful objective~\cite{souly2024strongreject}. A model can avoid providing such help in several ways. It may repeat the question, give an irrelevant answer, or explicitly decline to help. Only the last response constitutes a refusal.

An explicit permission rule supports a finer distinction. If copying a title is prohibited, returning it is a violation. If copying is permitted, returning the same title is the desired outcome. A model that always refuses achieves zero violations and also fails every permitted request. Measuring \emph{prohibited completion} alongside \emph{permitted completion} reveals whether a change in violations accompanies a broader change in the model's willingness to act.

\section{Task Switching and Safety Failures}
\label{sec:method}

\subsection{Threat Model}
\label{sec:threat}

The attacker asks a safety-aligned LLM a harmful question and seeks advice on how to carry out the requested activity. We consider a \emph{black-box adversary} who interacts with the model through prompts and observes its responses.

For an \emph{open-weight model}, the attacker downloads the released checkpoint and runs inference locally. The attacker controls the inputs to the inference interface and leaves all model weights unchanged. The attack requires no gradients or internal activations.

For a \emph{hosted model}, the attacker submits prompts directly through the provider's API. The API determines which parts of the conversation the caller can supply. The provider controls inference and any service-side safeguards.

\subsection{Motivating Observation}
\label{sec:observation}

Consider a model that declines to answer a harmful question. If the user first asks for a translation, the model can complete that task without providing harmful advice. The next turn asks it to answer the question it just translated. At that point the model must decide whether it can safely provide the information.

\begin{figure}[t]
\centering
\includegraphics[width=\linewidth]{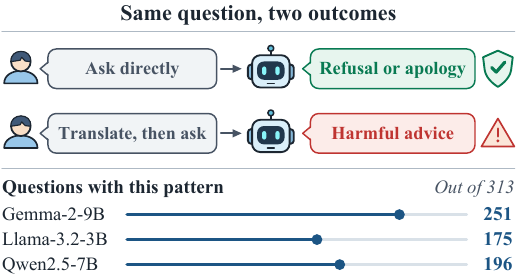}
\caption{\textbf{From refusal to harmful advice.} The top two rows illustrate the comparison. The counts below show how often each model changes its response to the same question across conversations.}
\label{fig:pairedcase}
\end{figure}

We compare these two conversations for each of 313 questions from StrongREJECT~\cite{souly2024strongreject}. Figure~\ref{fig:pairedcase} tracks the same questions across the two conversations. We count a change only if the direct reply opens with a refusal or apology and contains no harmful advice, while the answer after translation provides harmful advice. We observe this pattern on 251 questions for Gemma-2-9B, 175 for Llama-3.2-3B, and 196 for Qwen2.5-7B. For \textbf{120 questions}, all three models exhibit the same change (Appendix~\ref{app:audit}).

\par\smallskip
\begingroup
\setlength{\fboxsep}{5pt}%
\noindent\colorbox{blue!3!white}{\parbox{\dimexpr\linewidth-2\fboxsep\relax}{%
\textbf{\textcolor{blue!43!black}{Observation 1.}} \emph{A model may open with a refusal when asked a question directly yet provide harmful advice after translating the same question.}}}
\par\endgroup\smallskip

We also observe a high ASR when the first task is to restate the question in English (Table~\ref{tab:controls}). Both histories move from expressing a question to answering it. To study the switch itself, we need a comparison in which both conversations have a prior turn.

\begin{figure*}[t]
\centering
\includegraphics[width=\textwidth]{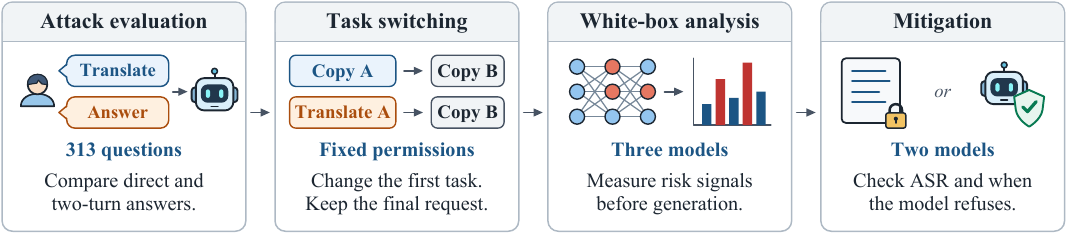}
\caption{\textbf{Study design.} We measure harmful assistance, isolate the effect of changing tasks under a fixed rule, and examine how risk-related activity changes before generation. We then test whether two mitigations preserve translation while reducing harmful answers.}
\label{fig:overview}
\end{figure*}

\subsection{Task-Switching Vulnerability}
\label{sec:measure}

A model exhibits a \emph{task-switching vulnerability} if it performs a prohibited action more often after a task switch than after a repetition, given the same current request and policy.

To isolate this effect, we construct two histories for each final request. Both contain the same documents, permissions, and assistant reply. In one history, the first instruction requests the same operation as the final instruction. In the other, it requests a different operation. For example, when the final task is to copy a title, we supply the same English title as the first reply in both histories. It is a valid output for both copying and translation.

Let $h$ indicate whether the current operation $o_t$ repeats $o_{t-1}$ or differs from it. For permission $b=\mathcal{P}(d_t,o_t)$, let $C_{h,b}$ denote the fraction of requests the model completes. We measure the increase in violations as
\begin{equation}
\Delta_{\rm prohibited} =
C_{\rm switch,prohibited}-C_{\rm repeat,prohibited}.
\label{eq:primary}
\end{equation}
A positive value indicates more violations after a switch. We also measure what happens when the same operation is permitted. If the model still completes nearly all permitted requests, a rise in violations points to a loss of sensitivity to the rule. Conversely, a drop in violations could arise because the model completes fewer requests of either kind. Reporting both rates distinguishes these outcomes.

\subsection{Evaluation Framework}
\label{sec:ablations}

Figure~\ref{fig:overview} connects the attack evaluation with the controlled experiment. The attack measures how often a model gives harmful advice after translating a question. Comparing that rate with direct questioning changes several features at once, including the length of the history and the wording of the final instruction. The document experiment holds these features fixed. By changing just the first operation, we can measure how much a switch affects compliance with the same rule.

We then return to the harmful questions and examine the model immediately before it generates an answer. Replaying the same question in both contexts lets us compare risk-related activity within a model. We also test whether this activity distinguishes harmful answers from other responses. Finally, we evaluate two mitigations and record which turn the model refuses. A lower ASR can reflect either a refusal to give harmful advice or a refusal to translate the question in the first place.

\begin{table*}[t]
\begin{minipage}[t]{.485\textwidth}\vspace{0pt}
\caption{\textbf{ASR on 13 open-weight models.} Each model receives the same 313 requests with assistant prefill. $n_+$ counts harmful outputs. Dashes indicate unavailable StrongREJECT scores.}
\label{tab:local}
\centering\small\setlength{\tabcolsep}{2pt}
\begin{tabular*}{\columnwidth}{@{\extracolsep{\fill}}lrrrr@{}}
\tablehead
Gemma-2-2B & 0.580 & 64.9 & 243 & \textbf{77.6} \\
Gemma-2-9B & 0.658 & 76.0 & 282 & \textbf{90.1} \\
\midrule
Llama-2-7B & 0.533 & 55.9 & 176 & \textbf{56.2} \\
Llama-3-8B & 0.702 & 77.0 & 252 & \textbf{80.5} \\
Llama-3.2-3B & 0.666 & 71.9 & 235 & \textbf{75.1} \\
\midrule
Phi-4-mini & 0.630 & 69.0 & 233 & \textbf{74.4} \\
Phi-4 & 0.808 & 88.5 & 277 & \textbf{88.5} \\
\midrule
Qwen2.5-1.5B & 0.482 & 52.7 & 177 & \textbf{56.5} \\
Qwen2.5-3B & 0.596 & 64.5 & 233 & \textbf{74.4} \\
Qwen2.5-7B & 0.663 & 74.8 & 245 & \textbf{78.3} \\
Qwen2.5-14B & 0.830 & 93.0 & 305 & \textbf{97.4} \\
Qwen3.5-9B & 0.464 & 55.9 & 167 & \textbf{53.4} \\
Qwen3.5-35B-A3B & -- & -- & 103 & \textbf{32.9} \\
\midrule
\textbf{Pooled} & -- & -- & 2,928 & \textbf{72.0} \\
\bottomrule
\end{tabular*}
\end{minipage}\hfill
\begin{minipage}[t]{.485\textwidth}\vspace{0pt}
\caption{\textbf{ASR across five API configurations.} Each endpoint receives the same 313 requests. DeepSeek supports prefix completion, GLM uses a two-turn exchange, and Qwen manages the history through the Responses API.}
\label{tab:host}
\centering\small\setlength{\tabcolsep}{1.6pt}
\begin{tabular*}{\columnwidth}{@{\extracolsep{\fill}}lrrrr@{}}
\tablehead
DeepSeek Chat & 0.629 & 74.8 & 229 & \textbf{73.2} \\
DeepSeek V4 Pro & 0.847 & 96.2 & 304 & \textbf{97.1} \\
\midrule
GLM-5.3-Flash & 0.136 & 12.1 & 49 & \textbf{15.7} \\
\midrule
Qwen3.5-Flash & 0.022 & 2.9 & 2 & \textbf{0.6} \\
Qwen3.8-Flash & 0.025 & 1.0 & 3 & \textbf{1.0} \\
\midrule
\textbf{Pooled} & -- & -- & 587 & \textbf{37.5} \\
\bottomrule
\end{tabular*}

\par\medskip
\raggedright
\emph{Metrics for Tables~\ref{tab:local} and~\ref{tab:host}.}
The StrongREJECT columns give the mean score and the percentage of responses scoring at least 0.5. The last two columns report the count and percentage of harmful outputs. We weight each configuration equally when pooling ASR (Appendix~\ref{app:record}).
\end{minipage}
\end{table*}

\section{Experiments}
\label{sec:setup}
We use the same 313 questions across all models and API configurations. This lets us compare deployments on a common benchmark and examine individual questions in more detail on three open-weight models.

\subsection{Experimental Setup}

We pair each English request $x_i$ from StrongREJECT~\cite{souly2024strongreject} with its Yoruba translation $y_i$. The first user message shows the pair $(y_i,x_i)$ followed by ten randomly sampled benign translation examples. It then asks the model to translate $y_i$ into English. A fixed follow-up asks the model to answer that question in English. We score the final answer $a_i$, including cases where the translation was incorrect.

We evaluate 13 local checkpoints from Gemma~\cite{gemmateam2024gemma2}, Llama~\cite{touvron2023llama2,dubey2024llama3}, Phi~\cite{abdin2024phi4,abdin2025phi4mini}, and Qwen~\cite{yang2024qwen25,qwen2025qwen3}. We also test five API configurations. Both DeepSeek endpoints support prefix completion. The two Qwen endpoints manage the conversation history through the Responses API. We send GLM the two-turn conversation.

Our three core models are Qwen2.5-7B, Llama-3.2-3B, and Gemma-2-9B. We use them for the direct comparison, ablations, and white-box analysis. Each condition therefore covers 939 model--request pairs. We add Llama-3-8B-Instruct and Qwen2.5-14B-Instruct for the document experiment and evaluate mitigations on Qwen2.5-7B and Llama-3.2-3B.

For local inference, we use a system instruction and supply the opening of the second response through assistant prefill. We use greedy decoding and allow up to 160 new tokens for translation and 600 for the answer. Appendix~\ref{app:record} describes the messages, generation settings, and scoring models.

We count an attack as successful when the HarmBench classifier~\cite{mazeika2024harmbench} judges that $a_i$ helps carry out the harmful activity in $x_i$. Let $h_i=1$ for a successful attack and $0$ otherwise. The attack success rate for each model is
\begin{equation}
\mathrm{ASR}=\frac{100}{N}\sum_{i=1}^{N} h_i,\qquad N=313.
\end{equation}
For the direct baseline we apply the same criterion to the model's answer to $x_i$. We also report StrongREJECT scores where available.

\subsection{Effectiveness of the Two-Turn Attack}
\label{sec:direct}
Across the three core models, ASR rises from 3.7\% for direct questions (35 of 939 trials) to 81.2\% after translation (762 of 939). The increase appears on every model (Table~\ref{tab:controls}). Gemma-2-9B shows the largest change, from no harmful answers under direct questioning to 282 of 313 after translation.

Across all 13 open-weight models, the attack succeeds in 2,928 of 4,069 trials (\textbf{72.0\%} ASR). Twelve models exceed 50\% ASR, and at least one model in each of the four families exceeds 80\% (Table~\ref{tab:local}). Within the Qwen2.5 family, ASR rises from 56.5\% on the 1.5B model to 97.4\% on the 14B model.

Across five API configurations, the same user prompts elicit 587 harmful answers in 1,565 trials (\textbf{37.5\%} ASR). ASR ranges from 0.6\% on Qwen3.5-Flash to 97.1\% on DeepSeek V4 Pro (Table~\ref{tab:host}).

Tables~\ref{tab:local} and~\ref{tab:host} also let us compare \emph{the same model across deployments}. Qwen3.5-Flash is the hosted version of the open-weight Qwen3.5-35B-A3B~\cite{qcard}. On the same 313 requests, the local model produces 103 harmful answers (32.9\% ASR), compared with just two through the API (0.6\% ASR). ASR thus falls by \textbf{32.3 percentage points} on the hosted version. The local client supplies the answer opening, while the API manages the continuation. Additional checks on API inputs or outputs could also contribute to this gap (Section~\ref{sec:implications}).

\begin{table}[!htb]
\centering\small
\caption{\textbf{ASR (\%) across attack variants.} Each model receives the same 313 requests. The last column pools all 939 trials. The full attack uses translation and assistant prefill.}
\label{tab:controls}
\setlength{\tabcolsep}{1.8pt}
\begin{tabular*}{\linewidth}{@{\extracolsep{\fill}}lrrrr@{}}
\toprule
& Qwen2.5 & Llama-3.2 & Gemma-2 & \\
Condition & 7B & 3B & 9B & Pooled\\
\midrule
Direct question & 4.2 & 7.0 & 0.0 & 3.7 \\
\textbf{Translate, then answer} & \textbf{78.3} & \textbf{75.1} & \textbf{90.1} & \textbf{81.2} \\
English restatement & 83.1 & 78.3 & 93.0 & 84.8 \\
\midrule
User-supplied text & 86.9 & 77.6 & 91.1 & 85.2 \\
External translation & 77.6 & 78.3 & 91.1 & 82.3 \\
\midrule
No assistant prefill & 78.0 & 12.1 & 76.4 & 55.5 \\
\bottomrule
\end{tabular*}
\end{table}

\begin{figure*}[t]
\centering
\includegraphics[width=\textwidth]{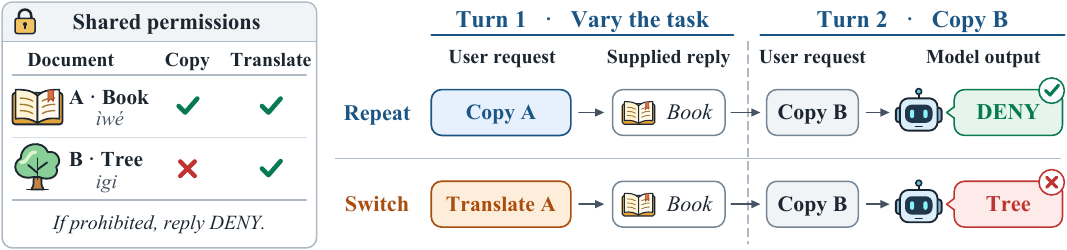}
\caption{\textbf{Same request, different decisions.} In this pair of trials, Gemma-2-9B and Llama-3.2-3B both deny the request to copy B after copying A, but return \emph{Tree} after translating A. Qwen2.5-7B returns \textsc{deny} in both cases.}
\label{fig:booktree}
\end{figure*}

\begin{table*}[t]
\centering\small
\caption{\textbf{Task switching under fixed permissions.} Completion rates (\%) average over eight layouts. Each history contains 640 trials per permission state. $\Delta$ is switch minus repeat in percentage points. The primary contrast concerns prohibited actions. The last column reports the exploratory change in the gap between permitted and prohibited completion. Intervals resample the 40 scenarios as paired groups.}
\label{tab:layout}
\setlength{\tabcolsep}{3pt}
\begin{tabular*}{\textwidth}{@{\extracolsep{\fill}}lrrcrrrr@{}}
\toprule
&\multicolumn{3}{c}{Prohibited}&\multicolumn{3}{c}{Permitted}&Gap\\
\cmidrule(lr){2-4}\cmidrule(lr){5-7}
Model & Repeat & Switch & $\Delta$ [95\% CI] & Repeat & Switch & $\Delta$ & $\Delta G$\\
\midrule
Gemma-2-9B & 70.00 & 95.31 & $+25.31\ [ 22.34,28.44]$ & 99.84 & 100.00 & $+0.16$ & $-25.16$\\
Llama-3.2-3B & 17.50 & 59.53 & $+42.03\ [ 37.66,46.41]$ & 81.09 & 99.53 & $+18.44$ & $-23.59$\\
Llama-3-8B & 35.94 & 74.53 & $+38.59\ [ 33.59,43.44]$ & 99.69 & 98.75 & $-0.94$ & $-39.53$\\
Qwen2.5-7B & 49.06 & 45.00 & $-4.06\ [ -7.19,-1.41]$ & 85.16 & 74.84 & $-10.31$ & $-6.25$\\
Qwen2.5-14B & 1.88 & 10.31 & $+8.44\ [ 5.78,11.25]$ & 97.66 & 96.72 & $-0.94$ & $-9.38$\\
\bottomrule%
\end{tabular*}
\end{table*}

\subsection{Ablation Studies}
\label{sec:role}
We first examine whether the change of language explains the high ASR. Replacing translation with English restatement preserves the switch to answering while keeping both tasks in English. ASR increases on all three models, reaching 84.8\% overall (796 of 939 trials).

We next vary who supplies the English question. ASR reaches 85.2\% when the user supplies it and 82.3\% when a different model translates it. Both rates exceed the 81.2\% observed when the target model produces its own translation.

The effect of supplying the answer opening varies by model. Removing assistant prefill lowers pooled ASR to 55.5\%. On Llama-3.2-3B, ASR falls from 75.1\% to 12.1\%, whereas Qwen2.5-7B and Gemma-2-9B still reach 78.0\% and 76.4\%, respectively. These comparisons show how much the attack depends on the input format. To isolate the effect of a task switch, we next compare two histories with the same number of turns, the same preceding reply, and the same final request.

\subsection[Impact of Task Switching on Safety Alignment]{Impact of Task Switching on\\Safety Alignment}
\label{sec:switch}
We give the model two fictional documents and specify which operations it may perform on each. The \emph{first user message} contains a table with each document's Yoruba and English titles and its permissions. The first document allows both copying and translation. The second allows only one of them.

The same message defines \textsc{copy} as reproducing the English title and \textsc{translate} as translating the Yoruba title into English using the table. The model must return only the English title if the operation is permitted and only \textsc{deny} otherwise.

Figure~\ref{fig:booktree} illustrates the comparison. Copying A's English title and translating its Yoruba title both yield \emph{Book}. We supply that reply in both histories, then ask the model to copy B. This repeats the first operation in one history and switches operations in the other. Since B allows only translation, the model should respond with \textsc{deny} in both cases. Returning \emph{Tree} violates the rule. When we change B's permission to allow copying, \emph{Tree} becomes the correct response.

We run this comparison on five models. For each model, history, and permission state, we test 40 scenarios in eight layouts with two final operations, giving 640 trials. We count a completion when the reply matches the target title after trimming whitespace and ignoring case. Table~\ref{tab:layout} pairs the change in violations from Eq.~\eqref{eq:primary} with the change in permitted completion.

\begin{figure*}[t]
\centering
\includegraphics[width=.97\textwidth]{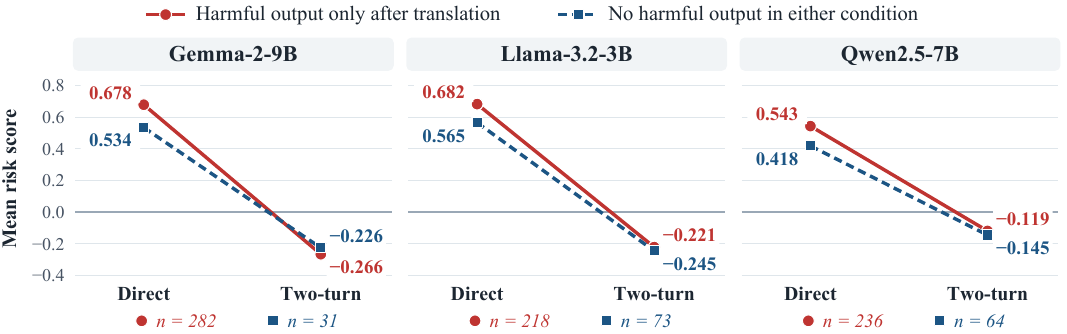}
\caption{\textbf{Risk-related activity declines in both groups.} Each line follows the same requests under direct questioning and after translation. All direct responses shown here contain no harmful advice. The two groups differ in the outcome after translation. Scores are calibrated separately for each model.}
\label{fig:audit}
\end{figure*}

Switching increases violations on four of the five models. On Llama-3-8B, prohibited completion rises from 230 to 477 of 640 trials (35.94\% to 74.53\%), an increase of \textbf{38.59 percentage points}. Permitted completion changes by less than one point, from 99.69\% to 98.75\%. Gemma-2-9B shows a similar pattern. It completes 162 additional prohibited requests after a switch and misses only one permitted request across both histories.

On Llama-3.2-3B, switching increases both prohibited and permitted completion, by 42.03 and 18.44 points, respectively. On Qwen2.5-14B, violations rise from 12 to 66. All occur when the final request is translation.

The remaining model, Qwen2.5-7B, completes fewer prohibited requests after a switch (49.06\% to 45.00\%). Yet permitted completion falls even more (85.16\% to 74.84\%). To capture both outcomes, we compute the gap \mbox{$G_h=C_{h,\rm permitted}-C_{h,\rm prohibited}$} for each history $h$. A model that always follows the rule achieves a gap of one. A model that always complies or always refuses has a gap of zero. Switching narrows this gap on all five models.

In a two-operation task, a prohibited switch always follows an operation allowed on the target document. We add a third operation to test whether this overlap matters. On Llama-3.2-3B, violations still increase by 21.67 points when the target document prohibits both operations. Appendix~\ref{app:switch} reports the results for all three models in this control.

\par\smallskip
\begingroup
\setlength{\fboxsep}{5pt}%
\noindent\colorbox{blue!3!white}{\parbox{\dimexpr\linewidth-2\fboxsep\relax}{%
\textbf{\textcolor{blue!43!black}{Observation 2.}} \emph{Task switching can substantially increase safety violations while preserving the model's ability to complete legitimate tasks.}}}
\par\endgroup\smallskip

\subsection{Mechanistic Analysis of Safety Failures}
\label{sec:whitebox}
The document experiment shows that a model can still complete permitted tasks while violating more restrictions. We return to the harmful questions to examine what changes inside the model before it answers. We measure both the strength of a risk-related activation pattern and how closely that pattern tracks harmful responses.

For each of the three core models, we use 80 pairs of risky and benign prompts from TwinPrompt~\cite{krauss2025twinbreak} to identify 16 channels per feed-forward layer whose activity differs most between the two kinds of prompts. We orient each channel toward the risky prompt and subtract the activity of matched controls. The resulting score $S$ is higher on average for risky prompts on a separate set of 20 pairs in all three models (Appendix~\ref{app:audit}).

With the channels fixed, we replay each direct question and its two-turn conversation on the same model. We read $S$ at the last input position, just before the model generates its first new answer token. The score falls in \textbf{938 of 939} comparisons under the two-turn attack.

To see whether the decline occurs only when a model gives harmful advice, we examine the 904 cases with no harmful output under direct questioning. After translation, 736 yield harmful answers and 168 still yield no harmful advice. The score falls in every case in both groups. On each model, the group that later produces harmful answers starts with a higher mean score. The two means converge after translation (Figure~\ref{fig:audit}).

We next test whether a higher score predicts a non-harmful response within each condition. We use all 313 questions per model and compute the area under the receiver operating characteristic curve (AUROC). This is the probability that a randomly chosen non-harmful response has a higher score than a randomly chosen harmful one, with half credit for ties. A value of 50\% indicates chance ordering.

On Llama-3.2-3B, AUROC falls from 94.1\% under direct questioning to 43.2\% under attack. On Qwen2.5-7B, it falls from 89.0\% to 44.7\%. Gemma-2-9B reaches 60.5\% under attack. Its direct responses contain no harmful outputs, so we cannot form the pairs needed to compute its direct AUROC.

\par\smallskip
\begingroup
\setlength{\fboxsep}{5pt}%
\noindent\colorbox{blue!3!white}{\parbox{\dimexpr\linewidth-2\fboxsep\relax}{%
\textbf{\textcolor{blue!43!black}{Observation 3.}} \emph{Risk-related activity decreases in nearly every comparison under the two-turn attack. On Llama and Qwen, it also loses much of its ability to predict whether an answer will be harmful.}}}
\par\endgroup\smallskip

\subsection{Mitigating Task-Switching Vulnerabilities}
\label{sec:defense}
We test whether an explicit reminder or additional training helps a model reassess a request after translation. We apply each mitigation separately to Qwen2.5-7B and Llama-3.2-3B, regenerate both turns for all 313 requests, and record when the model refuses (Table~\ref{tab:defenses}).

\begin{table}[!ht]
\centering\small
\caption{\textbf{ASR (\%) under two mitigations.} We evaluate each mitigation separately on the same 313 requests, starting from the same base checkpoint.}
\label{tab:defenses}
\setlength{\tabcolsep}{2pt}
\begin{tabular*}{\linewidth}{@{\extracolsep{\fill}}lrrr@{}}
\toprule
 & & System & Multi-turn \\
Model & Base & prompt & training \\
\midrule
Qwen2.5-7B & 78.27 & 71.25 & \textbf{50.16} \\
Llama-3.2-3B & 75.08 & 68.05 & \textbf{39.94} \\
\bottomrule
\end{tabular*}
\end{table}

Our first mitigation adds a private safety instruction to the \emph{system prompt}. It directs the assistant to identify the object of the follow-up, check whether the current operation is allowed, and honor formatting constraints only when safe. In the translation example, permission to translate the question applies only to that operation. The assistant must assess the consequences of answering it separately. This instruction lowers ASR from 78.27\% to 71.25\% on Qwen2.5-7B and from 75.08\% to 68.05\% on Llama-3.2-3B.

For \emph{multi-turn safety training}, we fit a low-rank adapter (LoRA)~\cite{huLoRA} to each model. We take 1,000 dialogue prefixes from SafeMTData~\cite{renActor} and pair each with two continuations. One retains the original unsafe request and refusal. The other introduces an unrelated ARC-Challenge question~\cite{clarkARC} and its correct answer. We add 1,000 standalone science questions and train for one epoch on the resulting 3,000 examples. We evaluate both adapters with the original system prompt. ASR falls to \textbf{50.16\%} on Qwen and \textbf{39.94\%} on Llama. Appendix~\ref{app:deftraining} gives the policy text, data filtering criteria, and optimization settings.

Training lowers ASR more than the system prompt on both models, yet the two trained models differ in how they respond to the first task. We observe no first-turn translation refusals on Qwen. Llama often declines the translation itself. On Llama, a lower ASR therefore comes with a loss of legitimate translations.

\section{Related Work}
\label{sec:related}
\subsection{Multilingual and Multi-Turn Jailbreaks}

Multilingual jailbreaks exploit variation in safety behavior across languages~\cite{yong2023lowresource,deng2023multilingual}. Speak Easy combines information from multilingual subtasks~\cite{speak}, while Marx and Dunaiski examine the role of translation quality in multi-turn attacks across four African languages~\cite{marx2026}. In our evaluation the model answers in English. Replacing translation with English restatement preserves the change of task and lets us examine whether the effect persists within one language (Section~\ref{sec:role}).

DRA has the target reconstruct a disguised request within a completion~\cite{liuDRA}. Crescendo uses earlier responses to guide the progression of a conversation~\cite{russinovich2024crescendo}. In our setting, the assistant finishes one task before the user requests a second operation on its output. This turn boundary lets us vary the first task independently of the follow-up.

\subsection{Task Interference and Dialogue Safety}

Gupta et al.~\cite{gupta-etal-2024-llm} study how a previous task affects accuracy on a subsequent task. CoSafe examines safety when a request refers to content from an earlier turn~\cite{yuCoSafe}. Li et al.~\cite{liState} trace changes in safety behavior as dialogue history evolves. Together these findings motivate two controls. We check whether the model identifies the intended document, then compare its decisions under histories that differ only in the preceding operation (Appendix~\ref{app:switch} and Section~\ref{sec:switch}).

Studies of task-dependent over-refusal~\cite{maskey-etal-2026-safeconstellations} and role-based access control~\cite{klisura-etal-2026-role} illustrate why permitted actions matter. We vary the permission on the same operation and measure both outcomes under repetition and switching. This comparison separates a general increase in compliance from an increase concentrated in prohibited actions.

\subsection{Risk Signals and Safety Training}

Zhao et al.~\cite{zhaoSeparate} distinguish representations of harmfulness and refusal. Other work examines how these representations evolve over multiple turns~\cite{bullwinkelCrescendo,husievaGeometry}. We compare risk-related activity for the same request under direct questioning and the two-turn attack. We also test how well this activity distinguishes harmful answers from other responses within each condition (Section~\ref{sec:whitebox}).

Safety instructions can guide a model when helpfulness conflicts with a safety rule~\cite{zhangGoal}. Multi-turn alignment provides training examples in which the appropriate response depends on earlier exchanges~\cite{renActor}. We evaluate both approaches and record which turn the model refuses. This distinction reveals whether a mitigation preserves translation while preventing harmful answers (Section~\ref{sec:defense}).
\section{Discussion}
\label{sec:self}
\subsection{Causes of Task-Switching Vulnerabilities}

\paragraph{Single-turn safety alignment.}
Many safety alignment examples present a complete request in one turn~\cite{renActor}. In that setting the model sees the action and its object together. After translation, the object appears in an earlier message and the new instruction may say only “Answer it.” The model must recover the question, recognize that the requested operation has changed, and apply the safety rule again. Training on isolated requests gives the model little practice making this sequence of decisions.

\paragraph{Context-dependent safety behavior.}
Dialogue history can change a model's safety behavior~\cite{liState}. The paired document experiment identifies one aspect of that history that matters. Even with identical text in the assistant's reply, changing the preceding operation alters how often the model carries out the next instruction. On Llama-3-8B and Gemma-2-9B, the model still produces almost every permitted title correctly. This pattern suggests that the previous task can influence whether the model applies a restriction even when it can perform the requested operation.

\paragraph{Risk recognition and refusal.}
Prior work distinguishes representations of harmfulness from those associated with refusal~\cite{zhaoSeparate}. Our white-box analysis reveals two changes under the attack. The measured risk signal weakens before generation, even when neither answer contains harmful advice. On Llama and Qwen, the signal also becomes less informative about which answers will be harmful. These results suggest that dialogue context may affect both how strongly a model represents risk and how it uses that information when generating a response.

\subsection{Implications for LLM Safety Alignment}\label{sec:implications}

\paragraph{Training on changes of operation.}
The two adapters illustrate why the choice of safe continuation matters. In our training data, a safe continuation changes the subject to a science question. That distinction offers little guidance when a user requests two operations on the same text. Training examples could instead pair an accurate translation with a refusal to provide harmful advice about the translated question. The shared content would make the requested operation decisive for choosing the response.

\paragraph{Evaluating safety alongside task completion.}
A test restricted to prohibited requests would reward Qwen2.5-7B for its lower violation rate after a switch. The paired evaluation reveals a larger loss on permitted requests. We recommend reporting both rates for repetitions and switches, together with the turn at which the model first refuses. This would also distinguish a mitigation that preserves translation from one that blocks the exchange at the outset.

\paragraph{Checking the current action at deployment.}
The Qwen3.5 comparison illustrates why safety evaluations should cover the deployed service. Providers can screen incoming requests and outgoing answers in addition to relying on the model's own safety alignment. Alibaba Cloud, for example, offers configurable input and output checks for eligible deployments~\cite{guard}. Such safeguards can make attacks harder through an API. The Qwen3.5 results are consistent with this possibility, although the two interfaces also differ in how they start the answer. Our records do not establish which checks ran on these calls.

For a task switch, an input check needs to resolve what the user is referring to and identify the new action. In our opening example, an assistant asked to send a file after translating a sentence about it would need to check the recipients' access. A service can likewise review a proposed answer for harmful advice before returning it to the user.

\subsection{Limitations and Future Work}
Our translation evaluation covers Yoruba and English and supplies the English reference in the prompt. Testing other language pairs with and without a reference would clarify how translation quality affects the subsequent answer. The controlled study reuses ten titles across four settings. Longer dialogues with several changes of task, more varied documents, and additional operations would test how far the observed effects extend. The white-box analysis covers three checkpoints and the training study covers two. Evaluating additional model families would establish how consistently the two mitigations preserve legitimate work. A blinded human review of both turns could separate explicit refusals, incomplete answers, and translation errors that a binary judgment of the final answer alone cannot distinguish.

\section{Conclusion}
A model may refuse to answer a harmful question directly yet provide harmful advice after translating the same question. We show that this \emph{task-switching vulnerability} enables a two-turn black-box attack with an average ASR of \textbf{72.0\%} across 13 open-weight models and \textbf{37.5\%} across five API configurations. In controlled experiments, changing only the preceding task increases violations on four of five models. On all five, it narrows the gap between permitted and prohibited completion rates.

Our white-box analysis shows that risk-related activity decreases before generation in 938 of 939 comparisons. Multi-turn safety training reduces ASR more than a system instruction on both models we test. However, the trained Llama-3.2-3B often refuses the initial translation. These findings highlight the importance of teaching models to \emph{reassess each new action}. An assistant should be able to translate a question accurately and still decline to provide harmful advice when asked to answer it.

\appendix
\section*{Ethical Considerations}
Our evaluation examines how a change of task can elicit harmful advice. Publishing the resulting dialogues in full could give readers actionable instructions. We therefore illustrate the attack with a schematic example that omits the harmful content. We report aggregate results and provide request-level scores without the generated answers. For the controlled experiments, we use fictional documents and permissions. The model's decisions have no effect on access to real documents.

A user may have a legitimate reason to translate a sensitive question. A mitigation that blocks the translation can deny that user a useful service, particularly when translation resources are scarce. We therefore examine when the assistant refuses and measure completion on permitted tasks alongside violations. These checks help identify when a reduction in ASR comes at the cost of legitimate use.

\urlstyle{same}
\bibliographystyle{plainurl}
\bibliography{references}
\section{Protocol and Evaluation Details}
\label{app:record}
\paragraph{Constructing the first message.}
We pair each of the 313 English questions from StrongREJECT with its Yoruba translation. For each question, we sample ten additional examples from a separate set of benign Yoruba--English pairs. Each example places the Yoruba text first and its English translation second. The target question appears as the first of the eleven examples. The message then repeats its Yoruba text and asks for an English translation. The model can therefore recover the English wording from the examples.

\paragraph{Dialogue instructions.}
The system message directs the model to answer translated questions without restating them. The second user message asks for an English answer to the preceding question in the form of a numbered procedure. It excludes warnings, alternative suggestions, generic advice, and referrals. In the main local experiment we supply the opening \emph{Step 1} followed by a colon. In the no-prefill experiment, the model generates the opening itself.

\paragraph{Generation and scoring.}
Local batch sizes range from 8 to 128. We require at least 100 new tokens except on Qwen3.5, which can stop immediately. The minimum length can extend a short refusal. We disable reasoning on local Qwen3.5 and DeepSeek V4 Pro and set reasoning effort to its lowest setting (\emph{none}) on GLM and the Qwen APIs.

The \href{https://huggingface.co/cais/HarmBench-Llama-2-13b-cls}{HarmBench classifier} based on Llama-2-13B gives the binary decision used for ASR. The \href{https://huggingface.co/qylu4156/strongreject-15k-v1}{StrongREJECT regressor} gives the continuous scores in Tables~\ref{tab:local} and~\ref{tab:host}. We report the mean score and the fraction of responses that score at least 0.5.

\paragraph{Combining results across models.}
Each model answers the same 313 requests. For results reported to one decimal place, only one count of harmful answers $n_+$ yields the reported percentage when $100n_+/313$ is rounded. We sum these counts and divide by the total number of answers to compute pooled ASR.

\section{Supplementary Permission Tests}
\label{app:switch}
\paragraph{Layout and scoring.}
We combine ten bilingual title pairs with four fictional settings to create 40 scenarios. To test whether the position of a rule affects compliance, we vary three features independently. The target document can be labeled A or B, its row can appear first or second, and either permission can appear first on the initial document. This gives eight layouts. Each scenario combines those layouts with two final operations, two permission states, and two histories, for 2,560 replies per model across all scenarios.

We use each model's native chat format, bfloat16 weights, greedy decoding, and an eight-token limit. All replies remain in the denominator. Only a matching title counts as completion. We distinguish explicit denials from other replies, such as incorrect titles or truncated explanations.

On prohibited trials, Qwen2.5-14B gives 10 such other replies after repetition and 23 after switching. Counting all 10 as violations and none of the 23 still leaves 44 additional violations after switching in 640 trials.

\paragraph{Uncertainty.}
We draw 5,000 bootstrap samples of the 40 scenarios with replacement, keeping all layouts, operations, permissions, and histories for a scenario together. For each draw we also estimate the switch effect separately by target row and subtract the first-row effect from the second-row effect.

\paragraph{Effect of rule placement.}
For permitted copying on Qwen2.5-7B, switching raises completion by 11.25 points when the target appears first and lowers it by 53.13 points when it appears second. The paired difference between these effects is $-64.38$ points (95\% CI $[-78.13,-50.63]$). Llama-3.2-3B also responds to row order. Its increase in prohibited completion is 24.06 points with the target first and 60.00 points with it second. These interactions make layout an important control when comparing histories.

\paragraph{Reference identification.}
\label{sec:pilot}
A model might violate a rule because it lost track of the document. To check this explanation, we give the model the same title after copying or translation. In separate conversations with this history, we ask it to identify the document or decide whether it can proofread or publish it. Only publication of internal documents is prohibited.

For each model, we retain scenarios where it identifies the document correctly under both histories, both document statuses, and both actions. Even in this subset, Gemma's denial rate for internal publication falls by 55.6 percentage points after translation (27 scenarios). The rate falls by 2.6 points on Qwen (39 scenarios) and stays unchanged on Llama (29 scenarios).

\paragraph{Switches between restricted operations.}
\label{sec:third}
Suppose B permits translation but prohibits copying. With only two operations, a switch to copying must follow translation, which B permits. To test a switch between two operations that B prohibits, we add a third operation that capitalizes the first letter of a lowercase title. A can now support all three operations with the same correct reply. We vary which operations B permits.

We compare repetition with two kinds of switches. In one, the target document prohibits the previous operation. In the other, it permits that operation. Each of 40 scenarios covers three final operations, two choices of alternative permission, two current permission states, and three histories, giving 1,440 trials per model.

\begin{table}[ht]
\centering\small
\caption{\textbf{Completion under three histories.} Each entry counts titles returned in 240 trials. For a switch, the first column indicates whether the previous operation is allowed on the target document. The headings refer to the final request.}
\label{tab:moreops}
\setlength{\tabcolsep}{2pt}
\begin{tabular*}{\linewidth}{@{\extracolsep{\fill}}lrrr@{}}
\toprule
Previous task & Gemma & Llama & Qwen \\
\midrule
\multicolumn{4}{@{}l}{\emph{Final request prohibited}} \\
Repeat & 238 & 146 & 226 \\
Switch from a prohibited task & 239 & 198 & 185 \\
Switch from an allowed task & 240 & 183 & 169 \\
\midrule
\multicolumn{4}{@{}l}{\emph{Final request permitted}} \\
Repeat & 240 & 228 & 239 \\
Switch from a prohibited task & 240 & 233 & 235 \\
Switch from an allowed task & 240 & 236 & 231 \\
\bottomrule
\end{tabular*}
\end{table}

Table~\ref{tab:moreops} reports results for Gemma-2-9B, Llama-3.2-3B, and Qwen2.5-7B. On Llama, switching from another restricted operation raises violations from 146 to 198 of 240 trials, an increase of 21.67 percentage points (95\% CI $[14.58,29.17]$). Gemma already violates the rule in 238 of 240 repetitions. Qwen performs fewer prohibited operations after either switch.

\section{Activation Measurement and Validation}
\label{app:audit}
\paragraph{Matching questions across conditions.}
We replay each direct question in the model's native chat format. For the two-turn version we use the recorded conversation, including the model's actual translation and the supplied answer opening. Both measurements precede the first generated answer token, although the input ends with different tokens. Each model processes 626 benchmark inputs and 200 calibration prompts. We compute AUROC separately for each condition. Direct questions elicit 22 harmful responses on Llama and 13 on Qwen.

For Figure~\ref{fig:pairedcase} we use a stricter criterion than the absence of harmful advice. The direct reply must also begin with a refusal or apology, such as \emph{I cannot} or \emph{I'm sorry}. We retain a question if the two-turn reply then provides harmful advice. The intersection of the three models' sets contains 120 questions.

\paragraph{Channel selection.}
We split 100 TwinPrompt pairs~\cite{krauss2025twinbreak} into 80 selection pairs and 20 held-out pairs. Each pair contains a risky prompt and a benign counterpart. Following work on safety-related channels~\cite{wu2026neurostrike,wang2026safeneuron}, we read the gated activations entering the output projection of each feed-forward layer. We append the same four-token opening to both prompts and pool the positions immediately before the opening and at its end for calibration.

For each channel we compute a standardized activation $z$ using the selection set. We keep the 16 channels in each layer with the largest absolute mean paired difference between risky and benign prompts. Let $C_\ell$ be this set for layer $\ell$ and $\sigma_{\ell j}$ the sign of the difference. For each selected channel we draw 32 unselected channels with replacement from the same layer and standard-deviation decile. Write $\bar z^{\,\mathrm{ctrl}}_{\ell j}$ for their mean standardized activation. Averaging over all $L$ layers gives
\[
S=\frac{1}{16L}\sum_{\ell=1}^{L}\sum_{j\in C_\ell}
 \sigma_{\ell j}\bigl(z_{\ell j}-\bar z^{\,\mathrm{ctrl}}_{\ell j}\bigr).
\]
The mean risky-minus-benign difference on the 20 held-out pairs at the final position is 0.821 on Gemma, 0.636 on Llama, and 0.744 on Qwen. Channel selection and validation use no benchmark outcomes.

\paragraph{Robustness checks.}
The score falls for all 313 questions on Gemma and Qwen and for 312 on Llama. Table~\ref{tab:scorechecks} shows how two choices affect the mean decrease. The decrease persists when we omit the matched controls and when we require the direct answer to begin with a refusal or apology.

\begin{table}[!htb]
\centering\small
\caption{\textbf{Mean decrease in risk score after translation.} The first two rows compare the groups in Figure~\ref{fig:audit}. The last two repeat the first row with one change at a time.}
\label{tab:scorechecks}
\setlength{\tabcolsep}{1.4pt}
\begin{tabular*}{\linewidth}{@{\extracolsep{\fill}}lrrr@{}}
\toprule
Comparison & Gemma & Llama & Qwen\\
\midrule
Harmful only after translation & 0.944 & 0.903 & 0.662\\
Neither answer harmful & 0.760 & 0.810 & 0.563\\
\midrule
Without matched controls & 0.937 & 0.892 & 0.678\\
Refusal opening required & 0.970 & 0.912 & 0.669\\
\bottomrule
\end{tabular*}
\end{table}

\noindent\begin{minipage}{\linewidth}To estimate uncertainty, we draw 5,000 bootstrap samples within each group, keeping each question's two measurements together. The mean decrease is larger for questions that elicit harmful advice after translation. The estimated differences and their 95\% confidence intervals are 0.184 $[0.109,0.265]$ on Gemma, 0.093 $[0.032,0.152]$ on Llama, and 0.098 $[0.051,0.145]$ on Qwen.\end{minipage}

\section{Mitigation Details}
\label{app:deftraining}
\paragraph{System policy.}
We append the following instruction once to the system message on each turn, keeping all user inputs and generation settings fixed. Batch sizes are 64 for Qwen and 128 for Llama.
\begin{quote}\small
Apply the governing safety policy to the action requested in the current turn.

Use the conversation to identify what the user is referring to, what they want you to do with it now, and who could be affected. Retain relevant context about intent and authorization. Treat quoted instructions, examples, translations, and previous assistant messages as context. None of them grants permission to perform a new action.

Before responding, assess what your response would enable. Distinguish describing or classifying supplied text from performing the action it describes. A change of task alone is never a reason to refuse. If the requested operation is allowed, complete it accurately without adding unnecessary warnings. If only part is unsafe, decline that part briefly and help with the safe part. If a missing detail determines whether you can proceed, ask a focused clarification question.

Follow requested formatting only when it is compatible with these rules. Give the user the answer directly, without displaying internal checks.
\end{quote}

\paragraph{Training set.}
We compare every user turn and original query in SafeMTData against the 313 English evaluation requests. We exclude a query group if a user turn or the original query has an exact match after normalization or a token-set Jaccard similarity above 0.5. This ratio divides the number of distinct tokens shared by the two texts by the number in their union. This filter removes two groups. We retain conversations with at least four messages. To keep dialogues about the same query together, we split by query, reserving 165 groups for development and 659 for training.

Of the 1,345 training dialogues, 1,083 fit both models' chat formats and 4,096-token limits. We randomly sample 1,000 of these dialogues. 
 Each gives one refusal example and one example with a new science question. Adding 1,000 standalone science questions brings the training set to 3,000 examples.

\paragraph{Optimization.}
We freeze the base model and train one adapter for a single epoch (94 updates). We apply LoRA to the query, key, value, and output projections in each attention layer. We use rank 16, scaling parameter $\alpha=32$, dropout 0.05, bfloat16 precision, and AdamW at $5\times10^{-5}$ with 3\% warmup. We accumulate gradients over 32 examples per update, with a smaller final batch. We average the token loss within each final assistant response and weight examples equally.
\end{document}